\documentclass[prb,twocolumn,superscriptaddress,preprintnumbers,amsmath,amssymb]{revtex4-2}
\usepackage{graphicx}
\usepackage{dcolumn}
\usepackage[dvipsnames]{xcolor}
\usepackage{amsmath,amsbsy,amssymb,scalefnt}
\usepackage{mathrsfs}
\usepackage{bm}
\usepackage{booktabs}
\usepackage[T1]{fontenc}
\usepackage{amsfonts}
\usepackage{amssymb}
\usepackage{colortbl}
\usepackage{textcomp}
\usepackage{mathtools}
\usepackage{hyperref}
\usepackage{xcolor}
\usepackage{graphicx}
\usepackage{siunitx}
\usepackage{physics}

\hypersetup{ pdfnewwindow=true, colorlinks=true, linkcolor=blue!20!red, anchorcolor=NavyBlue, citecolor=blue!20!red, filecolor=blue, menucolor=blue, urlcolor=blue}

\newcommand{\HC}[1]{\textcolor{magenta}{\fbox{HC} {\sl#1}}}
\usepackage[markup=default]{changes}

\begin{document}

\title{Floquet engineering of Chern topology in altermagnetic mirror Chern insulators}

\author{Mohammad Shafiei}
\affiliation{COMMIT, Department of Physics \& NANOlight Center of Excellence, University of Antwerp, Groenenborgerlaan 171, B-2020 Antwerp, Belgium}

\author{Hosein Cheraghchi}
\affiliation{School of Physics, Damghan University, P.O. Box 36716-41167, Damghan, Iran}

\author{Milorad V. Milo\v{s}evi\'c}
\email{milorad.milosevic@uantwerpen.be}
\affiliation{COMMIT, Department of Physics \& NANOlight Center of Excellence, University of Antwerp, Groenenborgerlaan 171, B-2020 Antwerp, Belgium}

\date{\today}

\begin{abstract}
We investigate the Floquet engineering of Chern topology in two-dimensional altermagnetic mirror Chern insulators under high-frequency, off-resonant driving. Using monolayer Tc$_2$Cl$_2$O as a representative system, we identify two distinct gap-closing mechanisms: a polarization-dependent reversal of the effective spin-orbit coupling, which reverses the topological mass at the Weyl-derived valleys, and the collapse of the renormalized mass, which drives the merger and gapping of the Weyl-derived valleys. The drive breaks the symmetry enforcing opposite sector Chern numbers, allowing inequivalent Floquet renormalization and sector-dependent transitions while preserving mirror-sector decoupling. As a result, increasing the drive amplitude produces a sequence of Floquet phases with different total and mirror Chern numbers, while the sign of the induced Chern number is controlled by the helicity of the incident light. We further show that these topological transitions are accompanied by characteristic changes in the transverse Hall response. Our results demonstrate how polarization, frequency, and amplitude of off-resonant light can control the redistribution of Chern topology between mirror sectors in altermagnetic systems.

\end{abstract}

\maketitle

\section{Introduction}\label{intro}

Crystalline symmetries provide a route to topological phases beyond classifications based solely on time-reversal symmetry~\cite{fu2011topological,hasan2010colloquium,hsieh2012topological,ando2015topological}. Among crystalline topological states, mirror Chern insulators (MCIs) are characterized by nontrivial topology within symmetry-resolved mirror subspaces and by a nonzero mirror Chern number, defined as the difference between the Chern numbers of the two mirror sectors~\cite{tanaka2012experimental,zhang2019catalogue,kargarian2013topological}. This crystalline topology supports symmetry-protected counterpropagating boundary states and can give rise to quantized spin transport~\cite{wang2026mirror,hsieh2012topological}. Extending MCIs to magnetic systems provides a setting in which crystalline topology can coexist with unconventional spin-dependent electronic structure~\cite{wang2026mirror,mukherjee2026type}.

Altermagnetism provides a natural setting for this interplay. As a distinct class of collinear magnetic order, altermagnets combine vanishing net magnetization with momentum-dependent spin splitting~\cite{vsmejkal2022emerging,song2025altermagnets}. This spin splitting originates from spin-lattice symmetries that relate opposite-spin sublattices through crystal rotations or mirror operations~\cite{jungwirth2026symmetry}. In contrast to conventional antiferromagnets, such symmetry relations can lift spin degeneracy even in the absence of spin-orbit coupling (SOC), producing characteristic momentum-dependent spin textures~\cite{vsmejkal2022emerging,jungwirth2025altermagnetism,lin2024observation}. The coexistence of altermagnetic order and crystalline symmetry therefore provides a setting in which magnetic and crystalline degrees of freedom are directly coupled at the level of the electronic structure~\cite{vsmejkal2022beyond,xiao2024spin}.

Recent studies have identified both mirror Chern~\cite{wang2026mirror,mukherjee2026type,antonenko2025mirror} and real Chern~\cite{wang2025real} topology in two-dimensional altermagnets. In particular, monolayer Tc$_2$X$_2$O (X=Cl, Br) has been identified as a representative platform exhibiting altermagnetism, mirror-spin coupling, and symmetry-protected Weyl points in the absence of SOC~\cite{wang2026mirror}. The Weyl points in the two spin channels carry opposite mirror eigenvalues, $m_z=\pm i$, and are gapped by SOC, producing opposite Chern numbers, $C_{\pm}=\pm 1$, in the two mirror sectors. The resulting mirror Chern number is therefore $C_M=(C_{+}-C_{-})/2=1$, while the total Chern number vanishes. The corresponding phases support helical edge states within the bulk gap and exhibit a quantized spin Hall response~\cite{wang2026mirror}. These results establish altermagnetic MCIs as a class of crystalline topological phases in which momentum-dependent spin splitting and mirror-sector topology coexist.

A natural question is whether this equilibrium topology can be redistributed or transformed by an external control parameter while preserving the underlying material and magnetic order. Periodic electromagnetic driving provides a route to such control by modifying the electronic structure through the time-dependent vector potential~\cite{rudner2020band,oka2019floquet}. In the high-frequency, off-resonant regime, the driven system can be described by an effective Floquet Hamiltonian in which virtual photon processes renormalize the parameters of the equilibrium Hamiltonian~\cite{cayssol2013floquet,oka2019floquet,mikami2016brillouin}. Floquet engineering has been used to induce and manipulate Chern topology in a variety of quantum materials~\cite{shafiei2025linearly,shafiei2024floquet,harper2020topology}, including altermagnetic systems~\cite{cheraghchi2026floquet}. In such settings, the amplitude, frequency, and polarization of the driving field provide control parameters for modifying band structures and topological responses~\cite{shafiei2025light}. This is no longer a purely theoretical prospect: a transient Floquet topological state has recently been observed directly in SnTe, where femtosecond pulses drive a light-induced band inversion in a structurally distorted phase that is topologically trivial in equilibrium~\cite{chassot2026floquet}. These developments raise the question of how an optical drive acts on the mirror-resolved topology of an altermagnetic MCI and whether it can generate a nonzero total Chern number from an equilibrium state with vanishing total Chern number.

Here, we investigate the Floquet engineering of Chern topology in an altermagnetic MCI under high-frequency electromagnetic driving. Starting from the low-energy Hamiltonian of the MCI, we introduce the light field through minimal coupling and derive the drive-renormalized parameters of both mirror sectors.
Before expanding, we establish which symmetries survive the drive. The horizontal mirror symmetry $M_z$ is preserved at every instant, because the vector potential lies in the plane; the Floquet Hamiltonian therefore remains block diagonal and each mirror sector retains a well-defined Floquet Chern number. The antiunitary symmetry $\mathcal{C}_{4z}=\{E^{s}\|C^{l}_{4z}\}\mathcal{T}$ that relates the two sectors is, by contrast, broken by the drive at every polarization, because it reverses the helicity of the light. Since this is the symmetry that enforces $C_{-}=-C_{+}$ in equilibrium, its breaking is what allows the two sectors to be renormalized inequivalently; in particular, they cannot be obtained from one another by the substitution $\eta\rightarrow-\eta$ alone.

We show that this inequivalent Floquet renormalization produces a sequence of topological transitions as the drive amplitude is increased, with gap closings associated with distinct mechanisms in the two mirror sectors. The resulting total and mirror-resolved Chern numbers can therefore be controlled by the amplitude, frequency, and helicity of the incident light. We further calculate the transverse Hall response while tracking the Fermi level within the driven bulk gap, directly relating the light-induced Chern topology to the Hall response. Our results demonstrate a mechanism for optically redistributing Chern topology between mirror sectors and generating light-controlled Chern phases in altermagnetic mirror Chern insulators.

The remainder of this paper is organized as follows. In Sec.~\ref{model}, we introduce the model Hamiltonian of the altermagnetic mirror Chern insulator and establish its equilibrium topological properties. We develop the high-frequency Floquet description, analyze the symmetries of the driven system, and derive the effective Hamiltonians for the two mirror sectors in Sec.~\ref{floquet}. Section~\ref{transition} investigates the resulting Floquet-driven Chern phase transitions and the evolution of the total and mirror Chern numbers. In Sec.~\ref{hall}, we examine the corresponding light-controlled anomalous Hall conductivity. Section~\ref{sec:experiment} discusses the experimental feasibility of the predicted transitions and the validity of the off-resonant high-frequency approximation. Finally, Sec.~\ref{conclusion} presents the summary and conclusions.

\section{System and Model Hamiltonian}\label{model}

We consider two-dimensional altermagnetic MCIs, in which momentum-dependent spin splitting is intertwined with crystalline mirror symmetry. In the presence of SOC, the electronic states separate into mirror sectors that can carry opposite Chern numbers, yielding a vanishing total Chern number and a nonzero mirror Chern number~\cite{antonenko2025mirror,zhang2026quantized}. A representative realization is provided by monolayer Tc$_2$X$_2$O (X=Cl, Br)~\cite{wang2026mirror}.

We describe the low-energy electronic structure using the symmetry constrained two-band $k\cdot p$ model established for monolayer Tc$_2$X$_2$O~\cite{wang2026mirror}. For the sector with Weyl points along $\Gamma$--$X$, the Hamiltonian in the absence of SOC is
\begin{equation}
\begin{aligned}
H_{0}^{+}(\mathbf{k})={}&
\left(t_xk_x^2+t_yk_y^2\right)\sigma_0
+\left(m+r_xk_x^2+r_yk_y^2\right)\sigma_z\\
&+v_yk_y\sigma_x ,
\end{aligned}
\label{eq:H0}
\end{equation}
where $\sigma_0$ is the identity matrix and $\sigma_{x,y,z}$ are Pauli matrices in the two-band basis. The parameters determine the low-energy dispersion and the positions and velocities of the Weyl points. SOC introduces the symmetry-allowed term
\begin{equation}
H^{+}(\mathbf{k})=H_{0}^{+}(\mathbf{k})+v_xk_x\sigma_y ,
\label{eq:HSOC}
\end{equation}
where $v_x$ characterizes the SOC term. This term gaps the Weyl crossings while preserving the horizontal mirror symmetry $M_z$, so that the resulting bands remain resolved into mirror sectors with eigenvalues $m_z=\pm i$.

\begin{figure}
    \centering
    \includegraphics[width=0.99\linewidth]{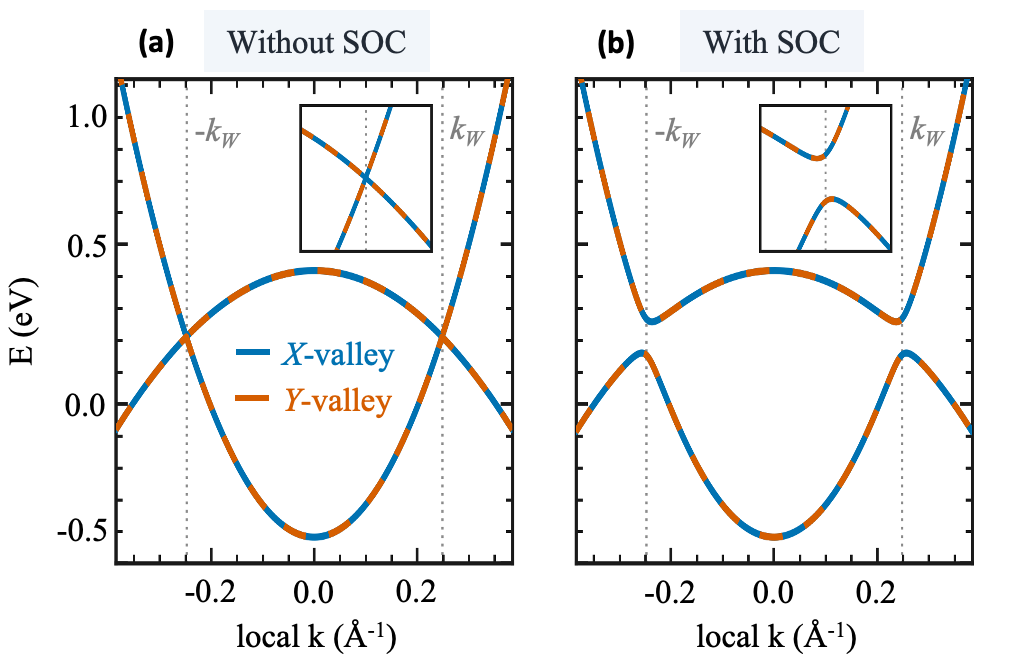}
    \caption{Low-energy band structures of monolayer Tc$_{2}$Cl$_{2}$O (a) without and (b) with spin-orbit coupling (SOC). Because the model is a local $k\cdot p$ expansion about each valley rather than a global crystal Hamiltonian, each sector is plotted against its own local momentum measured from $X$ or $Y$, on a common axis, rather than along a literal $X$--$\Gamma$--$Y$ path. Dotted lines mark $\pm k_W$. Without SOC the symmetry-protected Weyl crossings of the altermagnetic phase are present; SOC gaps them, giving the mirror Chern insulating phase.}
    \label{fig:fig1}
\end{figure}

The partner sector is not an independent fit: the two spin sublattices, and with them the two mirror sectors, are related by the antiunitary operation $\mathcal{C}_{4z}=\{E^{s}\|C^{l}_{4z}\}\mathcal{T}$~\cite{wang2026mirror}, which acts on momentum as a fourfold rotation followed by the inversion $\mathbf{k}\rightarrow-\mathbf{k}$ of $\mathcal{T}$. For the present model this gives
\begin{equation}
\begin{aligned}
&H^{-}(\mathbf{k})
=\sigma_z\left[H^{+}(\mathcal{R}\mathbf{k})\right]^{*}\sigma_z
=H^{+}(k_y,k_x),\\
&\mathcal{R}\mathbf{k}=(k_y,-k_x),
\label{eq:Hminus}
\end{aligned}
\end{equation}
where the second equality follows because conjugation reverses the sign of the $\sigma_y$ term and also conjugation by $\sigma_z$ reverses both the $\sigma_x$ and $\sigma_y$ terms, while the accompanying momentum rotation reverses it back. Because $\mathcal{C}_{4z}$ is antiunitary, it reverses the Berry curvature and therefore enforces 
\begin{equation}
C_{-}=-C_{+}
\label{eq:Cconstraint}
\end{equation}
in equilibrium, which is the origin of the vanishing total Chern number. Equation~\eqref{eq:Hminus} is written out explicitly here because $\mathcal{C}_{4z}$ also acts on the vector potential once the drive is switched on. The fate of Eq.~\eqref{eq:Cconstraint} under driving is analyzed in Sec.~\ref{sec:symmetry}.

\begin{table}[b]
\centering
\caption{Fitted model parameters for monolayer Tc$_{2}$Cl$_{2}$O and Tc$_{2}$Br$_{2}$O, taken from Ref.~\onlinecite{wang2026mirror}.}
\label{tab:parameters}

\setlength{\tabcolsep}{6pt}
\renewcommand{\arraystretch}{1.15}

\resizebox{0.90\columnwidth}{!}{%
\begin{ruledtabular}
\begin{tabular}{lcc}
 & Tc$_{2}$Cl$_{2}$O & Tc$_{2}$Br$_{2}$O \\
\hline
$t_x$ ($\mathrm{eV\,\mathring{A}^2}$) & 3.413 & 3.775 \\
$t_y$ ($\mathrm{eV\,\mathring{A}^2}$) & 4.484 & 3.917 \\
$m$ ($\mathrm{eV}$) & $-0.418$ & $-0.220$ \\
$r_x$ ($\mathrm{eV\,\mathring{A}^2}$) & 6.786 & 7.493 \\
$r_y$ ($\mathrm{eV\,\mathring{A}^2}$) & $-0.001$ & $-0.152$ \\
$v_y$ ($\mathrm{eV\,\mathring{A}}$) & $-2.019$ & $-1.888$ \\
$v_x$ ($\mathrm{eV\,\mathring{A}}$) & $-0.229$ & $-0.107$ \\
\end{tabular}
\end{ruledtabular}
}
\end{table}

\begin{figure*}
    \centering
    \includegraphics[width=0.99\linewidth]{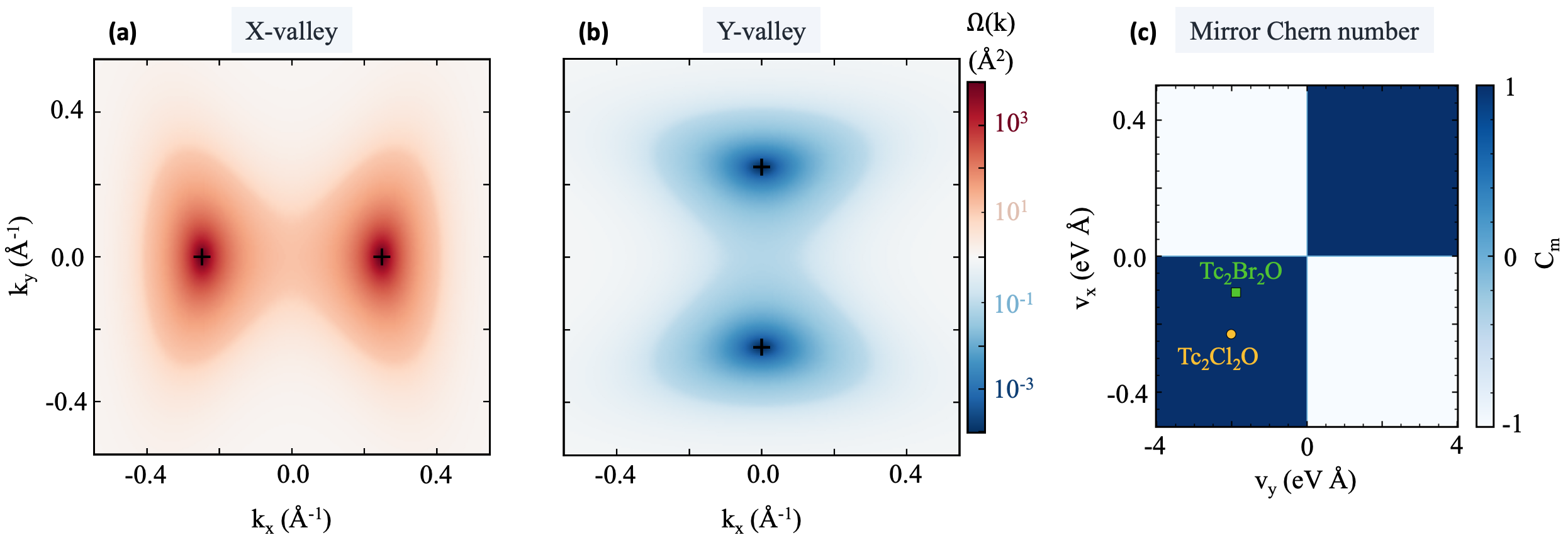}
    \caption{Topological characterization of the equilibrium altermagnetic MCI phase. (a,b) Berry curvature of the occupied band in the two mirror sectors, concentrated at the Weyl-derived valleys along $\Gamma$--$X$ and $\Gamma$--$Y$ respectively. (c) Mirror Chern number $C_M=\mathrm{sgn}(r_xv_xv_y)$ as a function of $v_x$ and $v_y$ for $r_x>0$, which is the case for both compounds; only the sign of $r_x$ enters. Both compounds lie in the $C_M=+1$ region.}
    \label{fig:fig2}
\end{figure*}

For the fitted parameters of Tc$_2$Cl$_2$O, the Weyl points occur at
\begin{equation}
k_W=\sqrt{-m/r_x}=0.2482~\text{\AA}^{-1},
\end{equation}
and SOC opens a gap
\begin{equation}
\Delta_{\rm SOC}=2|v_x|k_W=113.7~\text{meV}.
\end{equation}
The corresponding parameters for Tc$_2$Cl$_2$O and Tc$_2$Br$_2$O are listed in Table~\ref{tab:parameters}. We use Tc$_2$Cl$_2$O as the representative system below, since both compounds realize the same equilibrium topological phase. 

The Berry curvature of an occupied band is defined as
\begin{equation}
\Omega_{n}(\mathbf{k})=-2\,\mathrm{Im}\sum_{m\neq n}
\frac{\langle u_{n\mathbf{k}}|\partial_{k_x}H|u_{m\mathbf{k}}\rangle
\langle u_{m\mathbf{k}}|\partial_{k_y}H|u_{n\mathbf{k}}\rangle}
{(E_{n\mathbf{k}}-E_{m\mathbf{k}})^2},
\label{eq:berry}
\end{equation}
with the Chern number
\begin{equation}
C_n=\frac{1}{2\pi}\int d^2k \,\,\Omega_n(\mathbf{k}).
\label{eq:chern}
\end{equation}
Since the low-energy model is a local $k\cdot p$ expansion rather than a lattice Hamiltonian, the integral is evaluated from the local valley charges. 
The two Weyl-derived valleys within a given mirror sector carry equal sign contributions, while the two sectors have opposite Chern numbers. The mirror Chern number is therefore
\begin{equation}
C_M=\frac{C_+-C_-}{2}.
\label{eq:mirror_chern}
\end{equation}

The equilibrium Berry curvature distribution is shown in Fig.~\ref{fig:fig2}(a,b). In each mirror sector, the Berry curvature is strongly concentrated around the two Weyl-derived valleys. Although these valleys originate from opposite chirality Weyl points in the absence of SOC, their SOC-gapped contributions to the Chern number have the same sign within a given mirror sector. Each valley therefore contributes approximately $\pm\tfrac12$ to the Chern number \emph{within a given mirror sector}, with the two valley contributions adding rather than canceling. The antiunitary symmetry $\mathcal{C}_{4z}$ then relates the two mirror sectors to one another and enforces opposite sector Chern numbers, $C_{-}=-C_{+}$, as in Eq.~\eqref{eq:Cconstraint}.
The resulting mirror topology can also be obtained analytically. For the present model, the mirror Chern number is determined by
\begin{equation}
C_M=\mathrm{sgn}(r_xv_xv_y).
\end{equation}
Figure~\ref{fig:fig2}(c) shows this dependence in the $(v_x,v_y)$ parameter space for $r_x>0$, as realized in both compounds. Reversing the sign of either SOC coefficient or the corresponding velocity reverses the mirror Chern phase, while both Tc$_2$Cl$_2$O and Tc$_2$Br$_2$O lie in the $C_M=+1$ region.
For Tc$_2$X$_2$O, the equilibrium mirror sector Chern numbers are
\begin{equation}
C_+=+1,\qquad C_-=-1,
\label{eq}
\end{equation}
giving
\begin{equation}
C=C_++C_-=0,\qquad C_M=1.
\label{eq}
\end{equation}
Thus, the equilibrium state is a mirror Chern insulator with vanishing total Chern number. This provides the starting point for the Floquet engineering of Chern topology developed below.

\section{Floquet engineering under high-frequency light}\label{floquet}

Having established the equilibrium mirror Chern insulating state, we now consider its response to periodic electromagnetic driving. We focus on the high-frequency, off-resonant regime, where the driven system is described by an effective Floquet Hamiltonian~\cite{bukov2015universal,mikami2016brillouin}. The coupling to the light field is introduced through the Peierls substitution $\mathbf{k}\rightarrow\mathbf{k}+\mathbf{A}(t)$, with
\begin{equation}
\mathbf{A}(t)=A_{0}\left(\cos\omega t,\eta\sin\omega t\right),
\label{eq:At}
\end{equation}
where $A_0$ is the vector potential amplitude, $\omega$ is the driving frequency, and $\eta$ parametrizes the polarization. Thus, $\eta=0$ corresponds to linear polarization, $\eta=\pm1$ to circular polarization of opposite helicities, and intermediate values describe elliptical polarization. 

\subsection{Symmetry of the driven Hamiltonian}
\label{sec:symmetry}

The surviving symmetries of the driven Hamiltonian determine which topological invariants remain well defined and whether the equilibrium relations between them persist.

\emph{Horizontal mirror.}
Since the drive is in-plane, $A_z=0$, the horizontal mirror $M_z$ leaves the vector potential invariant. Consequently,
\begin{equation}
[M_z,H(\mathbf{k},t)]=0, \qquad \forall\,t .
\label{eq:Mz}
\end{equation}
The Floquet evolution therefore remains block diagonal in the $m_z=\pm i$ sectors, allowing separate Floquet Chern numbers $C_\pm$ and the mirror Chern number $C_M=(C_+-C_-)/2$ to be defined.

\emph{Antiunitary fourfold symmetry.}
In contrast, the drive breaks the antiunitary symmetry $\mathcal{C}_{4z}$ that enforces $C_-=-C_+$ in equilibrium. A symmetry involving time reversal would require, up to the corresponding momentum and sector transformations, a relation of the form
\begin{equation}
H^-(\mathbf{k},t)=\sigma_z\left[H^+(\mathcal{R}\mathbf{k},t_0-t)\right]^*\sigma_z .
\label{eq:antiunitary_test}
\end{equation}
Matching the Peierls-shifted momenta yields $\eta^2=-1$, which has no solution for real ellipticity $\eta$. Thus, no linear, elliptical, or circular polarization restores this antiunitary symmetry, and
the equilibrium constraint $C_-=-C_+$ is no longer enforced.

For circular polarization, $|\eta|=1$, a weaker relation survives under a time translation rather than time reversal:
\begin{equation}
H^-(\mathbf{k},t)=\sigma_z\left[H^+(\mathcal{R}\mathbf{k},t-\eta T/4)\right]^*\sigma_z,
\,\, T=\frac{2\pi}{\omega}.
\label{eq:timeshift}
\end{equation}
This relation connects the two driven sectors but does not restore the equilibrium Chern-number constraint. In the high-frequency expansion $H_{\mathrm{eff}}=H^{(0)}+\delta H$, where $\delta H$ denotes the leading commutator correction, complex conjugation reverses the commutator order and gives
\begin{equation}
\delta H[H^*]=-\bigl(\delta H[H]\bigr)^*.
\label{eq:signflip}
\end{equation}
Accordingly,
\begin{equation}
H_{\mathrm{eff}}^-(\mathbf{k})=\sigma_z\left[H^{(0)+}(\mathcal{R}\mathbf{k})-\delta H^+(\mathcal{R}\mathbf{k})\right]^*\sigma_z .
\label{eq:effrelation}
\end{equation}
The opposite sign of the drive-induced correction lifts the equilibrium constraint and produces sector-dependent renormalization and transition amplitudes, as reflected in Eqs.~\eqref{eq:eps0}--\eqref{eq:veffm}.

Interestingly, although the time-dependent Hamiltonian may break the antiunitary ($\mathcal C_{4z}$) symmetry, the effective Floquet Hamiltonian in Eqs.~\eqref{eq:eps0}--\eqref{eq:veffm} can preserve this symmetry through the corresponding transformation properties of its renormalized parameters, including ($m_{\mathrm{eff}}$), ($v_x$), and ($v_y$). Consequently, as long as the mirror symmetry is preserved and the bulk gap remains open, the driven system can support a Floquet mirror-Chern phase.  On the other hand, the effective Hamiltonian does not break $C_{4z}$ fourfold antiunitary symmetry as long as the sign of given parameters such as $m_{eff}$, $v_x$ and $v_y$ preserves.  When a gap-closing condition is reached,  the mirror-Chern insulating phase becomes ill-defined at the transition. 

For circular polarization, the same relation implies
\begin{equation}
H_{\mathrm{eff}}^-(k_x,k_y;\eta)=H_{\mathrm{eff}}^+(k_y,k_x;-\eta),\qquad |\eta|=1,
\label{eq:helicity}
\end{equation}
provided the momentum and sector conventions used above are adopted. Since $k_x\leftrightarrow k_y$ reverses orientation, this yields $C_\pm(-\eta)=-C_\mp(\eta)$ and hence $C(-\eta)=-C(\eta)$, where $C=C_++C_-$. For generic elliptical polarization, this relation need not hold, because the cycle-averaged sector Hamiltonians can already differ.

Thus, the surviving mirror symmetry keeps $C_M^F$ well defined, but does not require the total Chern number to vanish. When $C\neq0$, the driven phase is a Floquet Chern insulator rather than a phase constrained to have only a nonzero mirror Chern number.

\subsection{Effective Floquet Hamiltonian}\label{sec:heff}

Using the Fourier convention $H(t)=\sum_n H^{(n)}e^{-in\omega t}$, the effective Hamiltonian to first order in the high-frequency expansion is~\cite{eckardt2015high,shafiei2025linearly}
\begin{equation}
H_{\mathrm{eff}}
=H^{(0)}
+\sum_{n\ge1}\frac{[H^{(-n)},H^{(n)}]}{n\omega}
+\mathcal{O}(\omega^{-2}).
\label{eq:Floquet}
\end{equation}
For the present model, only the $n=1$ term contributes at this order, since $H^{(\pm2)}$ contain only $\sigma_0$ and $\sigma_z$ components and therefore commute. For the $+$ sector, the drive renormalizes the parameters as
\begin{align}
\varepsilon_0^{+}&=\frac{t_x+\eta^{2}t_y}{2}A_0^2, \label{eq:eps0}\\
m^{+}_{\mathrm{eff}}&=
m+\left(\frac{r_x}{2}+\frac{\eta^{2}r_y}{2}
+\frac{\eta v_xv_y}{\omega}\right)A_{0}^{2}, \label{eq:meff}\\
v_x^{+}&=v_x-\frac{2\eta r_xv_y}{\omega}A_{0}^{2},\qquad
v_y^{+}=v_y-\frac{2\eta r_yv_x}{\omega}A_{0}^{2}.
\label{eq:veff}
\end{align}
The quadratic coefficients $r_x$ and $r_y$ remain unchanged at this order. The scalar shift $\varepsilon_0^+$ does not affect the topology, but shifts the quasienergy bands and must therefore be retained when determining the position of the driven bulk gap.

The partner sector is obtained by applying the same procedure on $H^-({\bf k})$, Eq.~\eqref{eq:Hminus}, with the same physical vector potential. As established in Sec.~\ref{sec:symmetry}, the drive breaks $\mathcal{C}_{4z}$, so the two sectors are not related by the substitution $\eta\rightarrow-\eta$ alone, and the sign reversal of Eq.~\eqref{eq:signflip} acts on the $1/\omega$ terms. Explicitly,
\begin{align}
\varepsilon_0^{-}&=\frac{\eta^{2}t_x+t_y}{2}A_0^2, \label{eq:eps0m}\\
m^{-}_{\mathrm{eff}}&=
m+\left(\frac{\eta^{2}r_x}{2}+\frac{r_y}{2}
-\frac{\eta v_xv_y}{\omega}\right)A_{0}^{2}, \label{eq:meffm}\\
v_x^{-}&=v_x+\frac{2\eta r_xv_y}{\omega}A_{0}^{2},\qquad
v_y^{-}=v_y+\frac{2\eta r_yv_x}{\omega}A_{0}^{2}.
\label{eq:veffm}
\end{align}
The opposite signs of the helicity dependent corrections, which follow from Eq.~\eqref{eq:signflip}, and the interchange of $r_x$ and $r_y$ make the Floquet renormalization intrinsically sector dependent. These expressions constitute the central result underlying the phase diagram below.

\begin{figure}
    \centering
    \includegraphics[width=0.99\linewidth]{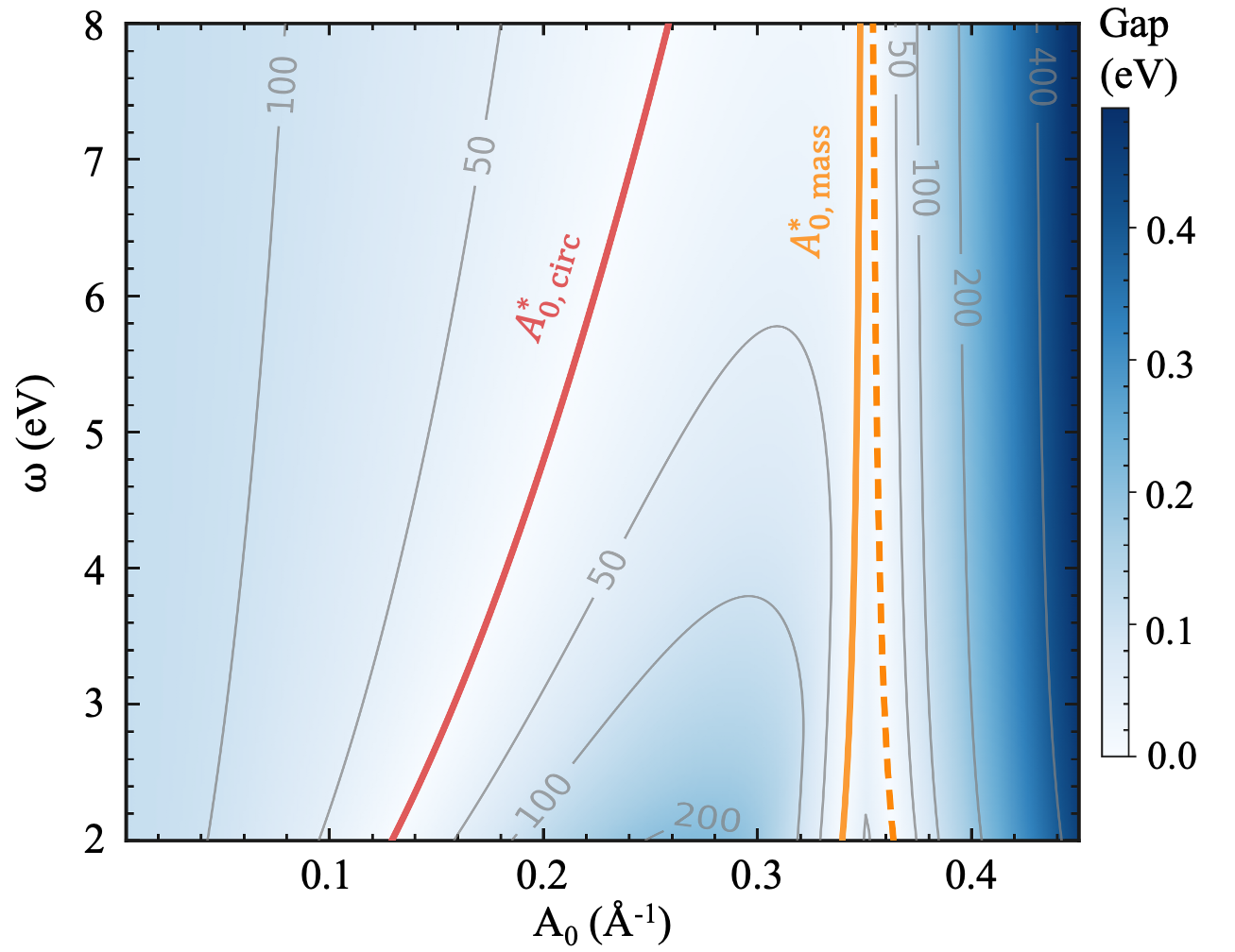}
    \caption{Bulk gap of the two mirror sectors as a function of driving frequency $\omega$ and amplitude $A_{0}$, for right circular polarization ($\eta=1$). Red line: $A_{0,\mathrm{circ}}^{*}$, where the effective SOC coefficient of the $+$ sector reverses sign. Orange lines: $A_{0,\mathrm{mass}}^{*}$ for the $+$ and $-$ sectors, where the corresponding renormalized mass collapses; the two are distinct, and the narrow region between them carries an odd Chern number.}
    \label{fig:fig3}
\end{figure}

The renormalized parameters give rise to two distinct mechanisms for closing the gap of a mirror sector, as summarized in Fig.~\ref{fig:fig3}. The first is a helicity dependent reversal of the effective SOC coefficient, obtained from $v_x^{+}=0$:
\begin{equation}
A_{0,\mathrm{circ}}^{*}
=\sqrt{\frac{v_x\omega}{2\eta r_xv_y}},
\label{eq:Acirc}
\end{equation}
with the corresponding condition for the $-$ sector obtained by $\eta\rightarrow-\eta$. For the parameters of Table~\ref{tab:parameters}, this condition is realized in the $+$ sector for $\eta>0$ and in the $-$ sector for $\eta<0$. At this transition, the SOC-induced mass at the Weyl-derived valleys changes sign, reversing their Chern contribution while leaving the valley positions unchanged. Since this correction is proportional to $\eta$, this mechanism is absent for linear polarization.

The second mechanism occurs when the renormalized mass vanishes,
\begin{equation}
A_{0,\mathrm{mass}}^{*,\pm}=\sqrt{\frac{-m}{\displaystyle\frac{r_{x(y)}}{2}+\frac{\eta^2r_{y(x)}}{2}\pm\frac{\eta v_xv_y}{\omega}}},
\label{eq:Amass}
\end{equation}
where the upper (lower) entries correspond to the $+$ ($-$) sector. At this point, the two Weyl-derived valleys merge at $\mathbf{k}=0$ and gap out together. When the effective mass term is positive, as follows from Eq.~\eqref{eq}, the Weyl points are eliminated, and consequently the system becomes a normal insulator. 

For linear polarization, $\eta=0$, the mass closing condition in the $+$ sector reduces to
\begin{equation}
A_{0,\mathrm{mass}}^{*,+}=\sqrt{-\frac{2m}{r_x}}=\sqrt{2}\,k_W,
\label{eq:AmassLinear}
\end{equation}
while the corresponding renormalization of the $-$ sector is proportional to $r_y$. Because $r_y\simeq0$ for Tc$_2$Cl$_2$O, the latter sector is only weakly affected by linear polarization. The peak fields and intensities corresponding to these amplitudes, and the off-resonance condition that constrains the choice of $\omega$, are assessed in Sec.~\ref{sec:experiment}.

\begin{figure*}
    \centering
    \includegraphics[width=0.82\linewidth]{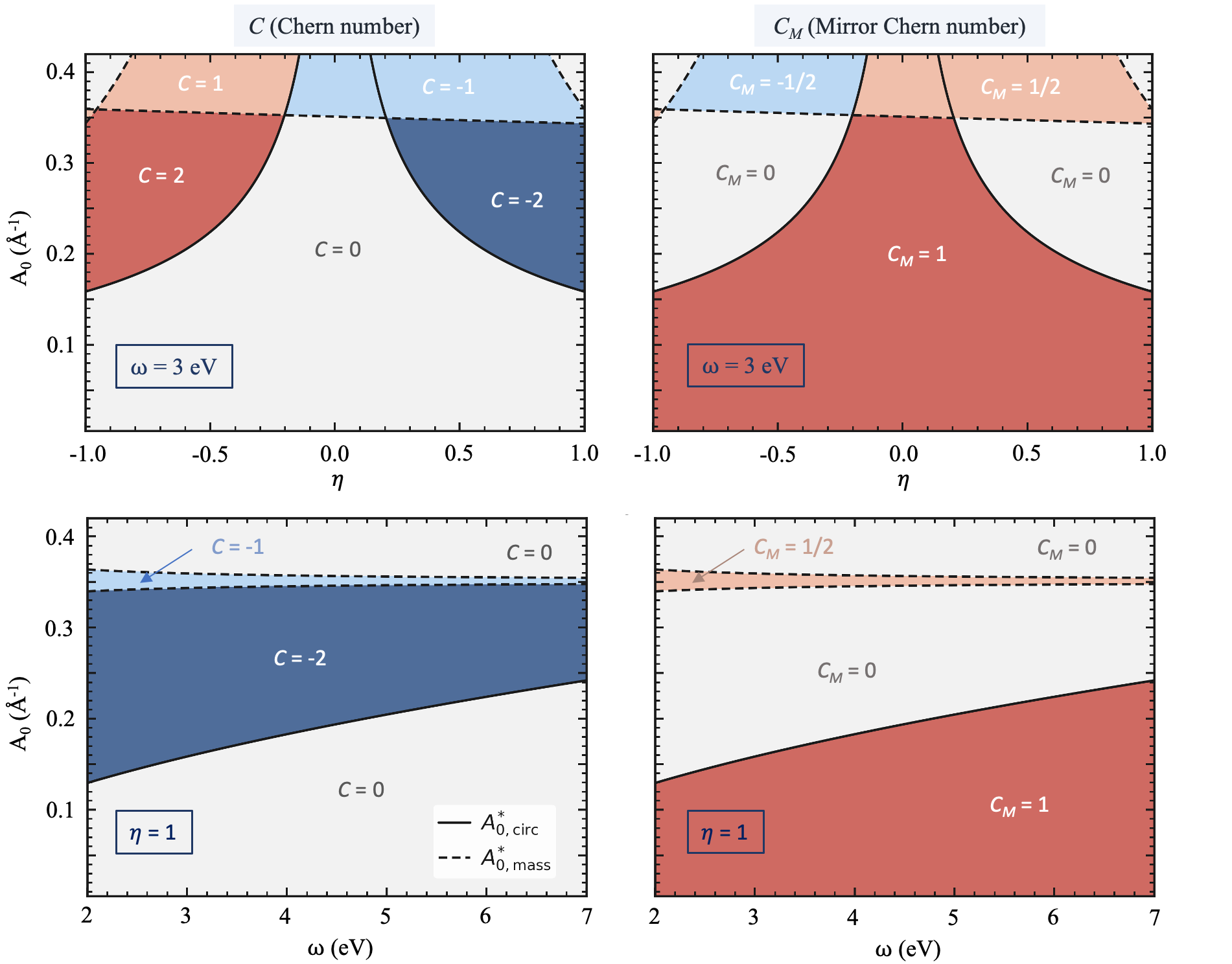}
    \caption{Floquet driven topological phase diagrams of monolayer Tc$_{2}$Cl$_{2}$O. (a),(b) Chern number $C$ and mirror Chern number $C_M$ in the $(A_0,\eta)$ plane at $\omega=3$~eV. (c),(d) The same invariants in the $(A_0,\omega)$ plane at $\eta=1$. Solid curves are $A_{0,\mathrm{circ}}^{*}$ for the two sectors, Eq.~\eqref{eq:Acirc}; dashed curves are $A_{0,\mathrm{mass}}^{*,\pm}$, Eq.~\eqref{eq:Amass}. The driven system passes from the equilibrium mirror Chern phase $(C,C_M)=(0,1)$ into an even Chern phase $(\mp2,0)$, then into an odd Chern phase with $|C|=1$ and $|C_M|=1/2$, and finally into a trivial phase $(0,0)$ once both sectors have gapped out.}
    \label{fig:fig4}
\end{figure*}

\section{Floquet-driven Chern phase transitions}\label{transition}

The evolution of the topological invariants under periodic driving is shown in Fig.~\ref{fig:fig4}. At weak driving, the system remains in the equilibrium mirror Chern phase, $(C,C_M)=(0,1)$. For increasing $A_0$, the first transition occurs when the effective SOC coefficient of one mirror sector changes sign at $A_{0,\mathrm{circ}}^{*}$. For $\eta>0$ ($\eta<0$), this occurs in the $+$ ($-$) sector, reversing its Chern number while leaving the other sector unchanged. The two sector Chern numbers therefore become equal, giving
\begin{equation}
(C,C_M):\quad
(0,1)\longrightarrow(\mp2,0),
\end{equation}
where the upper (lower) sign corresponds to $\eta>0$ ($\eta<0$). Thus, the helicity of the drive determines the sign of the resulting total Chern number.

Upon further increasing $A_0$, the two sectors undergo mass collapse transitions at distinct critical amplitudes, $A_{0,\mathrm{mass}}^{*,\pm}$. Between these transitions, one sector is topologically trivial while the other retains $|C|=1$, producing an odd Chern phase,
\begin{equation}
(C,C_M)=(\mp1,\pm\tfrac12).
\end{equation}
Once both sectors have undergone the mass collapse transition, the total Chern number vanishes and the system becomes topologically trivial. The complete sequence is therefore
\begin{equation}
(0,1)\longrightarrow(\mp2,0)
\longrightarrow(\mp1,\pm\tfrac12)
\longrightarrow(0,0).
\label{eq:sequence}
\end{equation}

\begin{figure*}[t]
    \centering
    \includegraphics[width=0.99\linewidth]{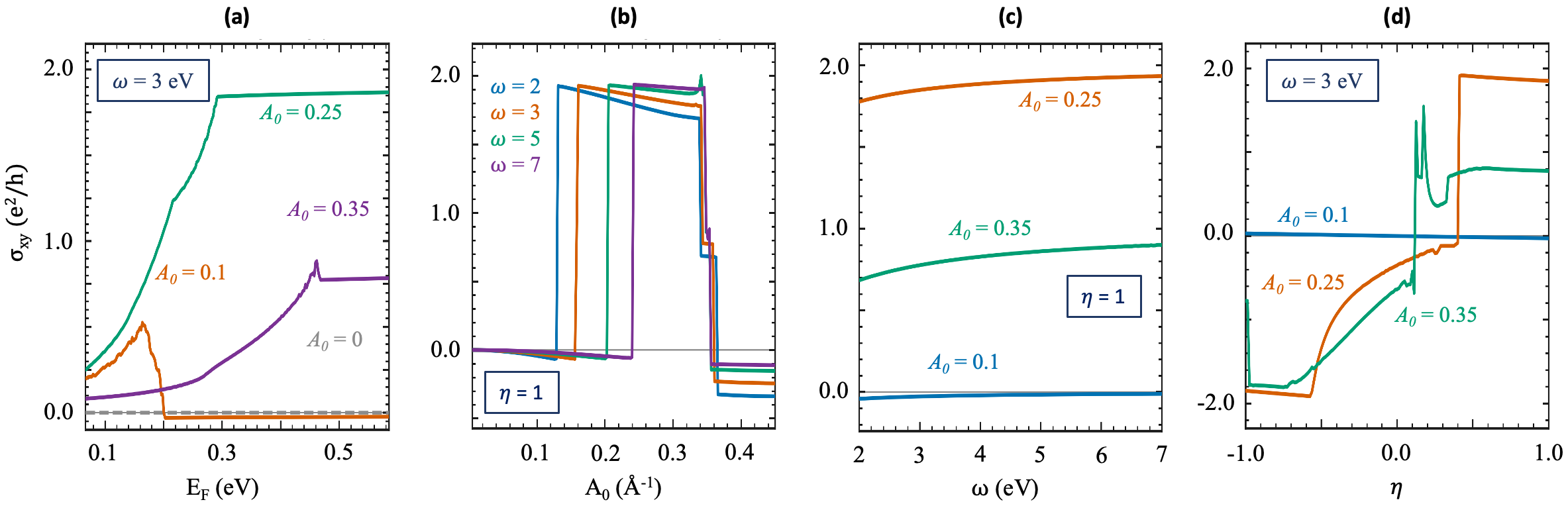}
    \caption{Light-controlled Hall conductivity $\sigma_{xy}$ of the driven altermagnetic MCI. (a) $\sigma_{xy}$ versus Fermi energy for several drive amplitudes ($\eta$=1). (b)--(d) $\sigma_{xy}$ versus drive amplitude, frequency and polarization, with the Fermi level recomputed at every point rather than held fixed: it is placed at charge neutrality evaluated locally around the valleys wherever a gap exists and continues smoothly through the windows where the two sectors' gaps do not overlap.}
    \label{fig:fig5}
\end{figure*}

The separation between the two mass collapse boundaries is controlled by the helicity dependent term $\eta v_xv_y/\omega$ in Eq.~\eqref{eq:Amass}. For circular polarization at $\omega=3$~eV, the two critical amplitudes differ by $0.016~\text{\AA}^{-1}$, while the difference decreases to $0.007~\text{\AA}^{-1}$ at $\omega=7$~eV. For elliptical polarization, the separation can become substantially larger because the two sectors acquire increasingly different mass renormalizations as $|\eta|$ decreases.

In the odd Chern regime, the sector-resolved Chern numbers provide the most direct characterization:
\begin{equation}
(C_+,C_-)=(0,\mp1).
\end{equation}
The corresponding $C_M=\pm\tfrac12$ follows algebraically from Eq.~\eqref{eq:mirror_chern}. Because $M_z$ is preserved by the drive, this quantity remains well defined; it should not, however, be interpreted as a conventional mirror Chern insulating phase, since the system already carries a nonzero total Chern number and the mirror grading is therefore no longer the protecting structure.

A further distinction arises for elliptical polarization. Because the scalar shifts $\varepsilon_0^\pm$ and the mass renormalizations differ between the two sectors, their bulk gaps need not overlap in energy. Consequently, over part of the elliptical-polarization regime the system becomes a compensated semimetal rather than a global insulator, even though the individual sector Chern numbers remain well defined. The topological sequence in Eq.~\eqref{eq:sequence} therefore characterizes the sector resolved topology, whereas the existence of a global insulating gap determines whether a quantized Hall response can be realized.

\section{Light-controlled anomalous Hall conductivity}
\label{hall}

The Floquet topological transitions have direct consequences for the intrinsic transverse charge response. Within the effective-band description, the anomalous Hall conductivity is given by
\begin{equation}
\sigma_{xy} = -\frac{e^2}{\hbar} \sum_n\int\frac{d^2k}{(2\pi)^2} f(E_{n\mathbf{k}}-E_F)\, \Omega_n(\mathbf{k}),
\label{eq:sigma_xy}
\end{equation}
where $f$ is the occupation function, $E_F$ is the Fermi energy, and $\Omega_n(\mathbf{k})$ is the Berry curvature defined in Eq.~\eqref{eq:berry}. For a Fermi level inside a global bulk gap, a consistently regularized model gives $\sigma_{xy}=-Ce^2/h$, where $C=C_++C_-$ is the total Chern number obtained by summing the contributions from the two mirror sectors. Thus, the equilibrium phase has vanishing total charge Hall conductivity, whereas the light-induced topological phases can exhibit a finite transverse response.

Because the drive renormalizes the band structure, the Fermi energy is determined at each parameter point using the local charge-neutrality prescription described above. When a global bulk gap exists, this prescription places the Fermi level at the center of the gap. Figure~\ref{fig:fig5}(a)
shows the resulting dependence of the Hall conductivity on $E_F$. After the SOC-reversal transition, the calculated response exhibits plateau-like features reaching approximately $(1.85\,e^2/h)$ in the ($|C|=2$) phase and ($0.77\,e^2/h$) in the odd-Chern phase. These values approach, but do not attain, the quantized magnitudes ($2e^2/h$) and ($e^2/h$), respectively. This deviation arises because the continuum ($k\cdot p$) model contains unbounded mirror-sector bands whose energy dispersions are shifted differently by the drive, with each sector developing its own local gap. Consequently, the model does not generally support a global bulk gap across the full spectrum. Although a local gap may open in one mirror sector, the Fermi level may simultaneously intersect a band belonging to the other sector. Consequently, partially occupied states contribute to the Kubo response, preventing exact quantization even when the Fermi level lies within a local gap of one mirror sector\cite{cheraghchi2026floquetarx}. The deviations persist upon momentum-grid refinement and
expansion of the integration window.  


The amplitude- and frequency-dependent Hall conductivities in Figs.~\ref{fig:fig5}(b) and~\ref{fig:fig5}(c) follow the topological sequence shown in Fig.~\ref{fig:fig4}. The response develops after the SOC-reversal transition, changes across the intermediate odd-Chern regime, and approaches zero after both mirror sectors undergo mass collapse. For circular polarization, reversing the helicity reverses the sign of the total Chern number and,
when the system remains gapped, the sign of the associated intrinsic Hall conductivity. Away from circular polarization, however, the Hall response need not be antisymmetric under $\eta\rightarrow-\eta$, because the two mirror sectors acquire different scalar and mass renormalizations under the drive.

When the gaps of the two mirror sectors do not overlap, the system is not a global insulator but a compensated semimetal. In this regime, the Hall conductivity is generally nonquantized and depends on the Fermi level through the Berry curvature of states near the Fermi surface \cite{haldane2004berry}. The local charge-neutrality prescription is then a model-dependent choice, and the resulting conductivity should not be interpreted as a topological plateau. Moreover, Eq.~\eqref{eq:sigma_xy} describes only the intrinsic Berry-curvature contribution
to the Hall response. Extrinsic contributions associated with disorder, including side-jump and skew-scattering mechanisms, are not included. The occupation function also represents an effective-band occupation prescription; the actual occupations in a driven steady state can depend on dissipation, coupling to a bath, and electronic heating. The results therefore characterize the intrinsic light-induced Hall response within the adopted effective-band framework, with the clearest topological interpretation in parameter regimes where a common bulk gap is present.

\section{Experimental feasibility and off-resonant regime}
\label{sec:experiment}

The critical vector-potential amplitudes can be translated into experimentally relevant electric-field strengths and intensities through
\begin{equation}
E_0=\frac{\hbar\omega}{e}A_0, \qquad I_\eta=\frac{1}{2}\epsilon_0cE_0^2(1+\eta^2),
\label{eq:fields}
\end{equation}
where all quantities are expressed in SI units when evaluating these relations. Here, $E_0$ denotes the amplitude of the major-axis electric-field component, and $I_\eta$ is the cycle-averaged intensity of the driving plane wave for the ellipticity convention used in this work. For circular
polarization, the critical vector-potential amplitude for the SOC-reversal transition scales as $A_{0,\mathrm{circ}}^*\propto\sqrt{\omega}$, implying a
critical electric field that increases as $E_0\propto\omega^{3/2}$. At photon energies $\hbar\omega=1$, $2$, and $3$~eV, the corresponding critical electric-field amplitudes are approximately $9.1$, $25.9$, and $47.5$~MV/cm, respectively. For circular polarization, these values correspond to cycle-averaged intensities of $2.2\times10^{11}$, $1.8\times10^{12}$, and $6.0\times10^{12}$~W/cm$^2$. The transition associated with mass collapse requires fields approximately two to three times larger, making it more demanding experimentally.

The required field strengths should be considered in the context of ultrafast Floquet-engineering experiments. For example, a recent study of Floquet physics in SnTe reported driving fields on the order of $3\times10^8$~V/m~\cite{chassot2026floquet}. This provides an experimental reference for intense-pulse driving, although the field scale reported there is below the critical fields estimated here, particularly at higher photon energies. The predicted transitions therefore motivate ultrafast pump--probe experiments while highlighting the challenge of reaching the required field amplitudes. The lower-frequency regime is especially relevant because it reduces the field required to induce the transition.

The choice of photon energy must also account for one-photon resonances. The fitted model has a spin--orbit-coupling gap $\Delta_{\rm SOC}=113.7$~meV, substantially smaller than the photon energies considered in the proposed driving regime. Consequently, one-photon resonant rings can occur in momentum space. Their separation from the Berry-curvature hot spots that control the topological transitions is therefore more relevant than the absence of resonances throughout the entire Brillouin zone. For $\hbar\omega=1$, $2$, and $3$~eV, the resonant ring is located at approximately $k=0.37$, $0.46$, and $0.53$~$\text{\AA}^{-1}$, respectively. These momenta lie outside the Berry-curvature peak centred at $k_W=0.248$~$\text{\AA}^{-1}$, whose characteristic width is approximately $0.02~\text{\AA}^{-1}$.


The validity of the leading-order high-frequency expansion is assessed by comparing its quasienergy spectrum with exact Floquet calculations in Sambe space. For $A_0=0.30~\text{\AA}^{-1}$ and $\eta=1$, the maximum spectral deviations between the spectrum arising from the effective high-frequency Hamiltonian and the exact Floquet Hamiltonian are $65.7$, $23.2$, $9.0$, and $1.4$~meV at photon energies of $3$, $5$, $8$, and $20$~eV, respectively. The deviation at $3$~eV is a substantial fraction of the driven gap, so phase boundaries obtained from the leading-order expansion at lower frequencies should be regarded as approximate. In particular, topological indices remain well defined only while the relevant quasienergy gaps stay open; quantitative predictions near a transition require particular caution when spectral corrections are comparable to the gap. Photon energies in the 
$1$--$2$~eV range offers a potential compromise between the required field strength and the separation of the resonant ring from the Berry-curvature hot spots. However, the validity of the high-frequency expansion in this frequency window should be established by comparison with exact Floquet calculations before quantitative predictions are made.

Finally, the polarization-dependent results should be interpreted with the driving protocol in mind. At fixed $A_0$, the cycle-averaged squared vector potential satisfies
\begin{equation}
\left\langle |\mathbf{A}(t)|^2\right\rangle =\frac{A_0^2}{2}(1+\eta^2),
\end{equation}
so varying $\eta$ at fixed $A_0$ also varies the cycle-averaged field intensity. Accordingly, the polarization sweeps in Fig.~\ref{fig:fig5}(d) correspond to fixed vector-potential amplitude, rather than fixed intensity. The predicted topological phases are intended to describe the transient
regime of ultrafast driving, before substantial electronic heating modifies the driven-state occupations.

\section{Summary and Conclusion}\label{conclusion}
We have investigated the Floquet engineering of Chern topology in two-dimensional altermagnetic mirror Chern insulators under high-frequency, off-resonant driving. Using the low-energy description of monolayer Tc$_2$X$_2$O ($X=\mathrm{Cl},\mathrm{Br}$), we established the equilibrium phase with $C=0$ and $C_M=1$ and derived the drive-renormalized parameters of both mirror sectors. The structural point is a symmetry one. The in-plane drive preserves the horizontal mirror symmetry, so the Floquet Hamiltonian stays block diagonal and each sector keeps a well-defined Chern number; but it breaks the antiunitary $\mathcal{C}_{4z}$ at every polarization, because that operation reverses the helicity of the light and no shift of the time origin can undo this. Breaking $\mathcal{C}_{4z}$ lifts the equilibrium constraint $C_{-}=-C_{+}$, and the resulting inequivalent renormalization of the two sectors produces two distinct gap-closing mechanisms, associated with reversal of the effective SOC-induced mass and collapse of the renormalized mass.

The resulting topological sequence is
\begin{equation}
(C,C_M)=(0,1)\rightarrow(\mp2,0)
\rightarrow(\mp1,\pm\tfrac{1}{2})\rightarrow(0,0),
\end{equation}
where the sign of the total Chern number is controlled by the helicity of circularly polarized light, while the transition boundaries are governed by the drive amplitude and frequency. The corresponding changes in topology are reflected in the transverse Hall conductivity, which develops near-quantized plateaus when a common driven bulk gap is present. Because the drive also shifts the position of this gap, tracking the Fermi level is essential for identifying the topological Hall response.

More generally, our results show that when the crystalline symmetry relating distinct topological sectors acts nontrivially on the driving field, periodic driving can break the equilibrium correspondence between those sectors and redistribute their Chern topology. This provides a mechanism for generating light-controlled Chern phases and transverse transport from an equilibrium mirror Chern state without modifying the underlying crystal or magnetic order.

\begin{acknowledgments}
This research was supported by the Research Foundation--Flanders (FWO-Vlaanderen), the FWO--FNRS EOS project ShapeME, and the Special Research Funds (BOF) of the University of Antwerp.
\end{acknowledgments}

\bibliography{references}

\end{document}